\documentclass{JHEP3}
\usepackage{amsmath}
\usepackage{epsfig}
\usepackage{ulem}
\usepackage{amssymb}
\usepackage{cancel}
\usepackage{graphicx}
\usepackage{caption}
\usepackage{needspace}
\let\bibcedilla\c
\let\additionalequationlabel\label
\def\pdfsetcolor#1{}
\preprint{}

\newcommand{\lba}{\left[\begin{array}}
	\newcommand{\rba}{\end{array}\right]}
\newcommand{\bea}{\begin{eqnarray}}
	\newcommand{\eea}{\end{eqnarray}}

\newcommand{\bean}{\begin{eqnarray}}
	\newcommand{\eean}{\end{eqnarray}}

\def\vphi {\varphi}

\def\eref#1{(\ref{#1})}

\def\d{{\rm d}}

\def\a{{\alpha}}

\def\c{{\gamma}}

\def\d{\partial}
\def\rmd{{\rm d}}

\def\Label#1{\label{#1}%
	\smash{\hbox to0pt{\raise1ex\hbox{\tiny[#1]}\hss}}}

\title{Conservative probe-limit scattering at arbitrary post-Minkowskian order in scalar-tensor theories}
\author{Hongbin Wang \footnote{Email: 101300488@seu.edu.cn } \\
	{\small  School of Physics and Shing-Tung Yau Center, Southeast University, Nanjing 210096, China }
}
\date{\today}
\abstract{We study the conservative probe-limit dynamics in massless scalar-tensor theories. Starting from the exact static, spherically symmetric exterior metric and the associated scalar field generated by an isolated body, we derive an explicit expression for the scattering angle that retains the full velocity dependence and allows for a general analytic dependence of the probe mass on the scalar field. We then extend the calculation to Einstein-scalar-Gauss-Bonnet gravity, where a non-minimal coupling term between the scalar field and the Gauss-Bonnet invariant is introduced. We determine the exterior metric and scalar field order by order in this coupling and derive the correction to the scattering angle from the resulting background. In both theories, we obtain an explicit expression for the scattering angle at arbitrary post-Minkowskian order.

}

\newpage
\begin{document}
\clearpage
\section{Introduction}
The direct detection of gravitational waves from compact binaries has opened a new era of gravitational physics, offering a unique opportunity to test general relativity (GR) and search for signatures of new physics \cite{LIGOScientific:2016aoc,LIGOScientific:2017vwq,Abbott:2021gwtc3,LVK:GWTC4}.
Such tests require high-precision theoretical predictions for the dynamics of compact binaries, particularly during the inspiral phase \cite{Blanchet:2024review,Blanchet:2023phasing}. The conservative dynamics of compact binaries can also be investigated through gravitational scattering, with the scattering angle providing a gauge-invariant observable~\cite{Damour:2016scattering}.

Two complementary approaches to the relativistic two-body problem are the post-Newtonian (PN) expansion~\cite{Blanchet:2024review,
Einstein:1938yz,Ohta:1973je} and the post-Minkowskian (PM) expansion~\cite{Bertotti:1956pxu,Kerr:1959zlt,Bertotti:1960wuq,
Westpfahl:1979gu,Portilla:1980uz,Bel:1981be}. The PN approach involves a small-velocity expansion in the weak-field regime, while the PM expansion is performed in powers of Newton's constant $G$, retaining the full velocity dependence at each order. In the past few years, significant progress has been made in the PM methods of relativistic two-body dynamics \cite{Kalin:2020mvi,KalinLiuPorto2020,Dlapa:2023hsl,Cheung:2018wkq,Bern:2019nnu,Mogull:2020WQFT,Jakobsen:2022retarded,Jakobsen:2023conservative,Driesse:2024scattering,Driesse:2024CalabiYau,Driesse:2026scattering}, driven by advances in quantum field theory and Feynman integrals. Although defined for unbound orbits, the scattering angle encodes information about the dynamics of bound binaries~\cite{Kalin:2019rwq,KalinPorto:bounds}.

In preparation for the next generation of gravitational-wave detectors, it is important to develop theory-dependent waveform templates for testing gravity beyond general relativity. Among the various extensions of general relativity, scalar-tensor (ST) theories have attracted considerable attention. In this work, we focus on massless ST theories, in which a scalar field is coupled to the metric. In these theories, the gravitational binding energy of compact bodies depends on the ambient scalar field. This dependence is encoded in the scalar-dependent mass of each body~\cite{Eardley:1975fgi,Damour:1992we}.

The conservative dynamics of compact binaries in massless ST theories
has been extensively studied within the PN framework.
Mirshekari and Will derived the conservative
equations of motion through 2PN order \cite{MirshekariWill:2PN}, which were subsequently extended
to 3PN order by Bernard~\cite{Bernard:3PNI,Bernard:3PNII}.
The corresponding scattering angle has also been calculated at
2PN~\cite{Usseglio:hyperbolic} and
3PN~\cite{Jain:2023scattering} orders. 
In Einstein-scalar-Gauss-Bonnet (ESGB) gravity, the coupling of the scalar field
to the Gauss-Bonnet (GB) invariant allows black holes to carry scalar charge~\cite{JulieBerti2019,Julie2023Scalarization,Kanti:1995,Antoniou:2017,Antoniou:2017hair}. 
The conservative binary dynamics in this theory has been studied
through 3PN order~\cite{JulieEtAl2023,AlmeidaZhou2024}.

In our previous work~\cite{Almeida:2026dynamics}, we computed the conservative scattering angle through 3PM order for arbitrary mass ratios in ESGB gravity.
In the limit of vanishing GB coupling, we recover the 3PM scattering angle in massless ST theories, in agreement with the independently calculation in~\cite{Bernard:2026scattering}. Using the 3PM scattering angles of~\cite{Almeida:2026dynamics,Bernard:2026scattering}, Swain et al.~\cite{Swain:scattering} derived the ESGB corrections to the effective-one-body (EOB) $w$-potential and compared the resulting scattering angles with numerical-relativity simulations.  
Wilson-Gerow~\cite{WilsonGerow:2025dynamics} also derived the
radial action through 3PM order in a general class of gravitational
theories including scalar-Gauss-Bonnet interactions.

In the probe limit, the motion of the lighter body is determined by the exterior fields of its heavier companion. This limit describes the leading-order conservative dynamics of extreme mass-ratio binaries~\cite{Gralla:2008derivation,Barack:2018review} and provides the zeroth-order solution in the self-force expansion~\cite{Cheung:massratio,Cheung:2024scattering, Driesse:2024scattering}. It also constrains the form of EOB Hamiltonians~\cite{Buonanno:1998EOB,Damour:2012EOB, Damour:2016scattering,Damour:2017highenergy,Julie:2017probe, Damour:2025LEOB}. 

In GR, the dynamics in the probe limit for two nonspinning bodies is governed by the geodesics of the Schwarzschild spacetime~\cite{Damour:2016scattering,Cheung:massratio}, allowing the scattering angle to be determined at arbitrary PM order~\cite{Damour:2017highenergy,Kol:probe,Dlapa:2023hsl}. It is therefore natural to investigate the scattering angle at arbitrary PM order in theories beyond GR. 
In massless ST theories, the exact static, spherically symmetric exterior solution has been known \cite{Fisher:1948,Just:1959,Janis:1968scalar,Julie:2017probe}.  
For a probe of constant mass, the scattering angle in this spacetime has been calculated through seventh order in the inverse impact parameter~\cite{Duan:2020deflection}. For a self-gravitating probe, however, the mass generally depends on the local scalar field, and its motion is no longer geodesic in the Einstein-frame metric~\cite{Julie:2017probe}. 
In ESGB gravity, Juli\'e and Berti obtained the static, spherically symmetric black hole solution through fourth order in the Gauss-Bonnet coupling $\alpha$ by perturbatively expanding the metric and scalar field about the Schwarzschild solution \cite{JulieBerti2019}. The calculation was then extended to seventh order in $\alpha$~\cite{AlmeidaZhou2024}.

In this work, we study the probe-limit dynamics in scalar-tensor theories and ESGB gravity. Based on the analytical metric and the scalar field in ST theories, we derive the conservative scattering angle at arbitrary PM order in the probe limit of massless scalar-tensor theories, allowing for a general analytic dependence of the probe mass on the scalar field.  We then extend the analysis to ESGB theory and determine the corresponding metric and scalar field through a perturbative expansion around the exact ST solution in the Gauss-Bonnet coupling $\alpha$.  From the resulting background, we derive the scattering angle at arbitrary post-Minkowskian order and give an explicit expression in both theories.


The remainder of this paper is organized as follows. In section~\ref{sec:metrics}, we first recover the exact static, spherically symmetric solution of massless ST gravity in the parametrization adopted by Juli\'e~\cite{Julie:2017probe}. Using this solution as the background, we then determine the metric and the scalar field in ESGB gravity order by order in the Gauss-Bonnet coupling $\alpha$. Based on the solution we derived, in section~\ref{sec:angles}, we compute the conservative scattering angle in the probe limit on each background and derive explicit expressions for its coefficients at arbitrary post-Minkowskian order. In appendix~\ref{app:checks}, we present the 2PM and 3PM GB corrections to the scattering angle. We check their low-velocity limit with the two-body Lagrangian of Juli\'e and Berti~\cite{JulieBerti2019} and the black-hole result with the static solution of Almeida and Zhou~\cite{AlmeidaZhou2024}.   Throughout this paper we use the signature $(-,+,+,+)$ and set $c=1$.

\section{Static spherically symmetric exterior solutions}\label{sec:metrics}
In this section, we derive the exact static, spherically symmetric exterior solution generated by an isolated body in massless scalar-tensor theories. By matching the asymptotic fields to the ADM mass and scalar charge of the central body, we recover the Fisher-Janis-Newman-Winicour solution~\cite{Fisher:1948,Just:1959,Janis:1968scalar} in the parametrization adopted by Juli\'e~\cite{Julie:2017probe}. This formulation allows us to extend the calculation to Einstein-scalar-Gauss-Bonnet gravity in a systematic manner. Taking the exact scalar-tensor solution as the background, we determine the metric and scalar field to arbitrary order in the Gauss-Bonnet coupling.

\subsection{The exact metric in massless scalar-tensor theories}
\label{sec:ST}

We start with the two worldlines in massless scalar-tensor theories and take the probe limit, $m_1 \ll m_2$, to isolate the vacuum exterior of the heavier body~\cite{Damour:1992we,Julie:2017probe}. 

\subsubsection{Action for massless scalar-tensor theories}
The action for compact binary systems in massless scalar-tensor theories is 
\begin{equation}
\begin{aligned}
\label{action_st}
S_{ST} & = S_{bulk} + S_{wl},  \\ 
S_{bulk}& = \frac{1}{16\pi G} \int d^4 x \sqrt{-g} (  \mathcal{R} - 2 g^{\mu\nu} \partial_{\mu}\varphi  \partial_{\nu} \varphi  ) , \\
S_{wl} & = - \sum_{a=1}^2 \int d\tau_a M_a(\varphi),~~~d\tau_a = \sqrt{-g_{\mu\nu}(x_a) dx_a^{\mu}dx_a^{\nu}}
\end{aligned}
\end{equation}
where $\tau_a$ is the proper time of body $a$, and $M_a(\varphi)$ denotes the scalar-dependent mass of body $a$ \cite{Eardley:1975fgi,Damour:1992we}.

\subsubsection{General solution of the vacuum field equations}
Consider the probe limit, i.e. $m_1 \ll m_2$, where $m_a = M_a(\vphi_0)$ denotes the asymptotic mass of body $a$. In this limit, body 1 moves as a test particle in the static and spherically symmetric metric generated by body 2. In the following we write $m_1 = m$ and $m_2 = M$.

Variation of the action \eqref{action_st} gives the equations of motion of the metric and the scalar field in vacuum \cite{Julie:2017probe}.
\begin{equation}
\begin{aligned}
\label{eqmotion}
\mathcal{R}_{\mu\nu} - \frac{1}{2}g_{\mu\nu} \mathcal{R} & = 2\partial_{\mu}\varphi\partial_{\nu}\varphi - g_{\mu\nu} (\partial \varphi)^2, \\
 \nabla_{\mu}\nabla^{\mu} \varphi & = \frac{1}{\sqrt{-g}} \partial_{\mu} (\sqrt{-g} g^{\mu\nu}\partial _{\nu} \varphi) =0.
\end{aligned}
\end{equation}
Assuming the metric is spherically symmetric and using the second line in \eqref{eqmotion}, we have the first integral~\cite{Julie:2017probe}.
\begin{equation}
\begin{aligned}
\label{solphi}
\sqrt{-g} g ^{RR} \frac{d\varphi}{dR } = C_1 \rightarrow \varphi(R) =\int dR \frac{C_1}{\sqrt{-g }g^{RR}} + C_2.
\end{aligned}
\end{equation}
We work in Just coordinates~\cite{Just:1959}, in which \(g_{tt}g_{RR}=-1\), and write the line element as
\begin{equation}
\begin{aligned}
\label{ds2ans}
ds^2 & = -e ^{v(R)} dt^2  + e^{-v(R)} dR^2 + e^{-v(R)} \Lambda (R)d\Omega^2,~~~d\Omega^2 = d\theta^2 +\sin^2 \theta d\psi^2
\end{aligned}
\end{equation}
To determine $\Lambda$ and $v$, we use the following relation between $G^{\nu}_{\mu}$ from the first line of \eqref{eqmotion}
\begin{equation}
\begin{aligned}
G_0^0 & = - G_1^1 = G_2^2 =G_3^3 = -\partial_R \varphi \partial^R \varphi
\end{aligned}
\end{equation}
The three independent mixed components computed from \eqref{ds2ans} are 
\begin{equation}
\begin{aligned}
G^0_0 & = \frac{e^v} {4} \left[ \frac{ 4\Lambda'' - 4v' \Lambda'  -4}{\Lambda} - \frac{\Lambda'^2}{\Lambda^2} -4v'' + (v')^2
\right] \\
G^1_1& = \frac{e^v}{4} \left[ \frac{\Lambda'^2}{\Lambda^2} - (v')^2 - \frac{4}{\Lambda}   \right]\\
G^2_2& = G^3_3 = \frac{e^v}{4} \left[ (v')^2 -\frac{\Lambda'^2}{\Lambda^2} + \frac{2\Lambda''}{\Lambda}
\right]
\end{aligned}
\end{equation}
Following the derivations in Refs.~\cite{Turimov:2022,Davlataliev:2026vkx}, we combine the components of the Einstein tensor to obtain
\begin{equation}
\begin{aligned}
\label{sumGij}
G^1_1 +G^2_2 & = \frac{e^v}{2\Lambda} (\Lambda''-2) =0\\
G^0_0 +G^1_1 & = \frac{e^v}{\Lambda} (\Lambda'' - \Lambda v'' -\Lambda' v' -2) =0\\
G^1_1 -G^0_0 & = e^v \left[ v'' -\frac{(v')^2}{2} + \frac{v'\Lambda ' -\Lambda''}{\Lambda}  + \frac{\Lambda'^2}{2\Lambda^2}
\right] = 2 \partial_R \varphi \partial ^R \varphi
\end{aligned}
\end{equation}
By the first line in \eqref{sumGij}, the general solution for $\Lambda(R)$ is 
\begin{equation}
\begin{aligned}
\Lambda(R) & = R^2 +2 C_3 R + C_4
\end{aligned}
\end{equation}
Substituting it back leads to 
\begin{equation}
\begin{aligned}
\label{vinte}
v(R) & = C_ 5 \int \frac{dR'}{ \Lambda(R')} +C_6 = C_5 \int \frac{dR'}{R'^2 +2 C_3 R' +C_4} + C_6= C_5 \int \frac{dR'}{(R'+C_3)^2 -(C_3^2 -C_4)} +C_6
\end{aligned}
\end{equation} 
Equation \eqref{sumGij} imposes the following constraints on the integration constant,
\begin{equation}
\begin{aligned}
\label{constra}
C_3^2 -C_4 & =C_1^2 +\frac{C_5^2}{4}
\end{aligned}
\end{equation}
For a real scalar field, the above relation leaves the following two cases. \\
\textit{Case 1. $C_3^2 > C_4$.} Direct integration of \eqref{vinte} gives 
\begin{equation}
\begin{aligned}
v(R) & = C_ 6 + \frac{C_5}{2\sqrt{C_3^2-C_4}} \ln (\frac{R+C_3 -\sqrt{C_3^2-C_4}}{R+ C_3 +\sqrt{C_3^2 -C_4}})
\end{aligned}
\end{equation}
Then the solution for the metric $g_{\mu\nu}$ reads 

\begin{equation}
\begin{aligned}
\label{gmunu}
ds^2 & =  - (\frac{R+C_3 -\sqrt{C_3^2-C_4}}{R+ C_3 +\sqrt{C_3^2-C_4}})^{\frac{C_5}{2\sqrt{C_3^2-C_4}}}  e^{C_6}dt^2  \\
&  +  (  \frac{R+C_3 -\sqrt{C_3^2-C_4}}{R+C_3 +\sqrt{C_3^2-C_4}}   )^{  -\frac{C_5}{2\sqrt{C_3^2-C_4}}  } e^{-C_6} dR^2  \\
& +  (  \frac{R+C_3 -\sqrt{C_3^2-C_4}}{R+C_3 +\sqrt{C_3^2-C_4}}   )^{  -\frac{C_5}{2\sqrt{C_3^2-C_4}}  } e^{-C_6} \Big( (R+C_3)^2 -(C_3^2-C_4)
\Big)  d\Omega^2,
\end{aligned}
\end{equation}
and the solution for the scalar field $\varphi(R)$ is 
\begin{equation}
\begin{aligned}
\label{phisol}
\varphi(R) & = \frac{C_1}{2\sqrt{C_3^2-C_4}} \ln (\frac{R+C_3-\sqrt{C_3^2-C_4}}{R +C_3 +\sqrt{C_3^2-C_4} }) +C_2
\end{aligned}
\end{equation}
\textit{Case 2. $C_3^2 = C_4$.}  The solution reads
\begin{equation}
\begin{aligned}
v(R) & = C_ 6  - \frac{C_5}{R+ C_3} ,~~\varphi(R) = C_2 - \frac{C_1}{R+C_3},  \\
ds^2 & = -e ^{C_6 - \frac{C_5}{R+C_3} } dt^2 + e^{-C_6 +\frac{C_5}{R+C_3}} ( dR^2 + (R+C_3)^2 d\Omega^2)
\end{aligned}
\end{equation}
The constraint \eqref{constra} forces $C_1 =C_5 =0$ in this case, which leads to the full solution on this branch
\begin{equation}
\begin{aligned}
ds^2 & =- e^{C_6} dt^2 + e^{-C_6} (dR^2 + (R+C_3) ^2 d\Omega^2 ), ~~\varphi = C_2
\end{aligned}
\end{equation}
This solution describes Minkowski spacetime, as can be seen after rescaling the coordinates to $t \to e^{\frac{C_6}{2}} t ,  R \to   e ^{-\frac{C_6}{2}} (R+ C_3) $. 

In the following discussion, we restrict our analysis to Case 1. For convenience, we shift the coordinate as $R\to R-C_3-\sqrt{C_3^2-C_4}$, with the results
\begin{equation}
\begin{aligned}
\label{gmunuphi}
ds^2 & = - e^{C_6}(1-\frac{2\sqrt{C_3^2-C_4}}{R}) ^{\frac{C_5}{2\sqrt{C_3^2-C_4}}} dt^2 + e^{-C_6}(1-\frac{2\sqrt{C_3^2-C_4}}{R})^{-\frac{C_5}{2\sqrt{C_3^2-C_4}}} dR^2 \\
& + e^{-C_6}R^2 (1-\frac{2\sqrt{C_3^2-C_4}}{R})^{1-\frac{C_5}{2\sqrt{C_3^2-C_4}}} d\Omega^2 \\
\varphi(R) & = \frac{C_1}{2\sqrt{C_3^2-C_4}} \ln (1- \frac{2\sqrt{C_3^2-C_4}}{R}) +C_2\\
\end{aligned}
\end{equation}

\subsubsection{Exterior solution}
To determine the remaining constants in the expressions for the metric and scalar field \eqref{gmunuphi}, we examine the asymptotic behavior of the metric and the scalar field $\varphi(R)$ as $R\to \infty$,
\begin{equation}
\begin{aligned}
\varphi & = C_2 -\frac{C_1}{R} + \mathcal{O} (\frac{1}{R^2})\\
g_{00} &= - \frac{1}{g_{11}} =  -e^{C_6} + \frac{e^{C_6}C_5}{R} + \mathcal{O}(\frac{1}{R^2})
\end{aligned}
\end{equation}
The Newtonian limit gives $g_{tt} = -1 + \frac{2GM}{R} $ at spatial infinity. Matching the asymptotic behavior fixes $C_5 = 2GM$ and $C_6 = 0$. The coefficient $C_2$ represents the asymptotic background value of the scalar field, $\varphi_0$,
\begin{equation}
\begin{aligned}
\varphi_0 & = C_2 = \lim_{R\to \infty} \varphi(R)
\end{aligned}
\end{equation}
The time coordinate is normalized by $g_{tt}\to-1$. 
Matching the asymptotic scalar field to the scalar charge of the central body~\cite{Julie:2017probe,AlmeidaZhou2024}  gives
\begin{equation}
\begin{aligned}
C_1 & = G M'(\varphi_0) = GMs
\end{aligned}
\end{equation}
where the sensitivity $s$ is defined by $s\equiv \frac{M'(\varphi_0)}{M}$.
Combining the above, we have the results 
\begin{equation}
\begin{aligned}
\additionalequationlabel{metricST}
\label{solmetricst}
\varphi(R) & = \frac{s}{2\sqrt{s^2+1}} \ln(1-\frac{2\sqrt{s^2+1}GM}{R}) + \varphi_0 \\
ds^2 & = - A(R) dt^2 + \frac{1}{A(R)} dR^2 + C(R) d\Omega^2,~~d\Omega ^2 =d\theta^2 + \sin^2\theta d\psi^2
\end{aligned}
\end{equation}
with 
\begin{equation}
\begin{aligned}
\label{AC}
A(R) & = (1-\frac{2GM \sqrt{s^2+1}}{R}) ^{\frac{1}{\sqrt{s^2+1}}} , \\
C(R) & = R^2 (1-\frac{2GM\sqrt{s^2+1}}{R}) ^ {1-\frac{1}{\sqrt{s^2+1}}}
\end{aligned}
\end{equation}

In the absence of a scalar charge, i.e. $s=0$, the scalar field reduces to its asymptotic value $\vphi_0$, and the metric recovers the Schwarzschild solution. Introducing $q=\sqrt{s^2+1}$, we find the metric satisfies the following simple relations, 
\begin{equation}
\begin{aligned}
A C & = R^2 -2q GM R \\
 C \frac{dA}{dR}& = 2GM \\
AC \frac{d\vphi}{dR} & = GMs
\end{aligned}
\end{equation}
which provide the zeroth-order background for the perturbative expansion in the Gauss-Bonnet coupling.

\subsection{Perturbative solution in ESGB theory}\label{sec:ESGB}

We expand the ESGB exterior about the exact scalar-tensor solution \eqref{solmetricst}--\eqref{AC} in $\epsilon=\alpha/(GM)^2$ at fixed $R,M,s,\varphi_0$. For any field or source write $X=\sum_{k\ge0}\epsilon^kX^{(k)}/k!$, with $\phi_k=(\varphi-\varphi_0)^{(k)}$.

\subsubsection{Action and vacuum field equations}

The ESGB bulk action is written as \cite{JulieBerti2019,AlmeidaZhou2024}
\begin{equation}
\begin{aligned}
\label{ESGBaction}
S_{ESGB} &= \frac{1}{16\pi G}\int \rmd^4x\,\sqrt{-g}\,
\bigl[\mathcal R-2g^{\mu\nu}\partial_\mu\varphi\,\partial_\nu\varphi
+\alpha f(\varphi)\mathcal G\bigr],\\
\mathcal G &= \mathcal R_{\mu\nu\rho\sigma}\mathcal R^{\mu\nu\rho\sigma}
-4\mathcal R_{\mu\nu}\mathcal R^{\mu\nu}+\mathcal R^2 .
\end{aligned}
\end{equation}
The dimensionless function is expanded as $f(\varphi)=\sum_{\ell\ge 1}\frac{f_\ell\phi^\ell}{\ell!}$ with $f_{\ell} \equiv \frac{d ^{\ell} f(\varphi)}{d \varphi^{\ell}} |_{\varphi\to \varphi_0}$. Its constant term proportional to $f_{0}$ is topological in the four-dimensional action so we omit it here. Variation gives
\begin{equation}
\begin{aligned}
\label{eqesgb}
\mathcal{R}_{\mu\nu} &= 2\partial_{\mu} \varphi \partial_{\nu} \varphi - 4 \alpha \mathcal{K}_{\mu\nu} \\
\nabla_{\mu}\nabla^{\mu} \varphi & = -\frac{\alpha}{4} f' ( \varphi) \mathcal{G}
\end{aligned}
\end{equation}
with
\begin{equation}
\begin{aligned}
\label{eq:GBsource}
\mathcal{K}_{\mu\nu} & = (  \mathcal{P} _{\mu\rho\nu\sigma}  -\frac{1}{2} g_{\mu\nu} \mathcal{P}^{\lambda} _{\rho\lambda\sigma}     )  \nabla^{\rho} \nabla^{\sigma} f(\varphi) \\
\mathcal{P}_{\mu\nu\rho\sigma} & = \mathcal{R}_{\mu\nu\rho\sigma} -2 g_{\mu [ \rho} \mathcal{R}_{\sigma] \nu} + 2 g_{\nu [ \rho} \mathcal{R}_{\sigma]\mu}  + \mathcal{R} g_{\mu [ \rho } g_{\sigma ] \nu}
\end{aligned}
\end{equation}
Brackets denote antisymmetrization with weight $1/2$. In the gauge of~\eqref{solmetricst}, $\mathcal R_{\theta\theta}-(C/A)\mathcal R_{tt}=1-\tfrac12\,\rmd^2(AC)/\rmd R^2$, so
\begin{equation}
\begin{aligned}
\label{dr2ac}
\frac{d^2}{dR^2}(AC) & = 2+8\epsilon (GM)^2\left(\mathcal K_{\theta\theta}-\frac CA\mathcal K_{tt}\right).
\end{aligned}
\end{equation}

\Needspace{7\baselineskip}
\subsubsection{Radial recursion relations} \label{subsec:metric-recursion}

At fixed $R$, $M$, $s$ and $\varphi_0$, we expand the metric functions and the scalar field in powers of $\epsilon=\alpha/(GM)^2$ as
\begin{equation}
\begin{aligned}
A(R;\epsilon) &= A^{(0)}(R)+\sum_{k=1}^{\infty}\frac{\epsilon^k}{k!}\,A^{(k)}(R),\\
C(R;\epsilon) &= C^{(0)}(R)+\sum_{k=1}^{\infty}\frac{\epsilon^k}{k!}\,C^{(k)}(R),\\
\varphi(R;\epsilon) &= \varphi(R)+\sum_{k=1}^{\infty}\frac{\epsilon^k}{k!}\,\phi_k(R).
\end{aligned}
\end{equation}

Equations~\eqref{solmetricst} and~\eqref{AC} give the zeroth-order fields $A^{(0)}(R)$, $C^{(0)}(R)$ and $\varphi(R)$. 
Taking $k\ge1$ derivatives of~\eqref{dr2ac}, the $tt$ equation and the scalar equation with respect to $\epsilon$ gives
\begin{equation}
\begin{aligned}
\label{eq:allk}
\frac{d^2}{dR^2}\bigl(C^{(0)} A^{(k)} + A^{(0)} C^{(k)}\bigr) & = 8 k (GM)^2 (\mathcal{K}_{\theta\theta}  -\frac{C}{A} \mathcal{K}_{tt}  )^{(k-1)} - \sum_{i=1}^{k-1} \binom{k}{i} \frac{d^2}{dR^2}\bigl(A^{(i)} C^{(k-i)}\bigr)\\
\frac{d}{dR}\!\Bigl(C^{(0)}\frac{d}{dR}A^{(k)} + \Bigl(\frac{d}{dR}A^{(0)}\Bigr) C^{(k)}\Bigr) & = -8k (GM)^2 (\frac{C}{A}    \mathcal{K}_{tt} ) ^{(k-1)} - \sum_{i=1}^{k-1} \binom{k}{i} \frac{d}{dR}\!\Bigl(C^{(i)}\frac{d}{dR}A^{(k-i)}\Bigr)\\
 \frac{d}{dR}\!\Bigl[(AC)^{(0)}\frac{d}{dR}\phi_k + (AC)^{(k)}\frac{d}{dR}\varphi(R)\Bigr]& = - \frac{k(GM)^2}{4}  (C f'(\varphi)\mathcal{G})^{(k-1)} - \sum_{i=1}^{k-1} \binom{k}{i} \frac{d}{dR}\!\Bigl[(AC)^{(i)}\frac{d}{dR}\phi_{k-i}\Bigr]
\end{aligned}
\end{equation}
At each order $k$, \eqref{eq:allk} allows us to determine the $k$th-order $A$, $C$ and $\phi_k$ through the lower orders. To derive the metric functions and the scalar field, we introduce the following auxiliary functions
\begin{equation}
\begin{aligned}
\label{eq:radialfluxB}
P=AC,\qquad Q=C\,\frac{\rmd A}{\rmd R},\qquad
T=P\,\frac{\rmd\phi}{\rmd R}.
\end{aligned}
\end{equation}
The asymptotic behavior of the metric and the scalar field as $R\to \infty$ implies that $Q \to 2GM$
 and $T \to GMs $. We further fix the origin of the radial coordinate by
requiring $\rmd(P-P^{(0)})/\rmd R\to0$ as $R \to \infty$, where $P^{(0)}=R(R-2qGM)$. With this choice, the radial component of the field equations implies that $P-P^{(0)}\to 0 $ as $R\to \infty$. Integrating the radial field equations with these boundary conditions, we obtain
\begin{equation}
\begin{aligned}
\label{eq:fullfluxintegralsB}
P(R;\epsilon)&=R(R-2qGM)+8\alpha\int_R^\infty(\rho-R)
\left(\mathcal K_{\theta\theta}-\frac{C}{A}\mathcal K_{tt}\right)\rmd\rho,\\
Q(R;\epsilon)&=2GM+8\alpha\int_R^\infty
\frac{C}{A}\mathcal K_{tt}\,\rmd\rho,\\
T(R;\epsilon)&=GMs+\frac{\alpha}{4}\int_R^\infty
C f'(\varphi)\mathcal G\,\rmd\rho .
\end{aligned}
\end{equation}
By imposing asymptotic flatness, $\lim_{R\to \infty} A =1 $ and $\lim_{R \to \infty}\varphi =\varphi_0$, we have
\begin{equation}
\begin{aligned}
\label{eq:fullfieldsB}
A(R;\epsilon)&=\exp\!\left[-\int_R^\infty\frac{Q(\rho;\epsilon)}{P(\rho;\epsilon)}\,\rmd\rho\right], 
C(R;\epsilon) =\frac{P(R;\epsilon)}{A(R;\epsilon)},\\ 
\phi(R;\epsilon)& =-\int_R^\infty\frac{T(\rho;\epsilon)}{P(\rho;\epsilon)}\,\rmd\rho .
\end{aligned}
\end{equation}
Expanding $P$, $Q$ and $T$ in $\epsilon$ and imposing the boundary conditions discussed above, we have 
\begin{equation}
\begin{aligned}
\label{eq:kfieldsB}
A^{(k)}(R)&=-A^{(0)}(R)\int_R^\infty
\frac{1}{P^{(0)}A^{(0)}}\sum_{i=1}^{k}\binom{k}{i}
\left(Q^{(i)}A^{(k-i)}-P^{(i)}\frac{\rmd A^{(k-i)}}{\rmd\rho}\right)\rmd\rho,\\
C^{(k)}(R)&=\frac{1}{A^{(0)}(R)}
\left(P^{(k)}(R)-\sum_{i=1}^{k}\binom{k}{i}A^{(i)}(R)C^{(k-i)}(R)\right),\\
\phi_k(R)&=-\int_R^\infty\frac{1}{P^{(0)}}
\left(T^{(k)}-\sum_{i=1}^{k}\binom{k}{i}
P^{(i)}\frac{\rmd\phi_{k-i}}{\rmd\rho}\right)\rmd\rho .
\end{aligned}
\end{equation}

\section{Conservative scattering angles in the probe limit}\label{sec:angles}
In this section, we calculate the conservative scattering angle in the probe limit using the exterior solutions obtained in section \ref{sec:metrics}. Within the Hamilton-Jacobi formalism, the scattering angle can be obtained by differentiating the radial action with respect to the angular momentum $J$ at fixed energy $E$ \cite{Damour:2016scattering,Damour:2017highenergy,Dlapa:2023hsl}. In addition to modifying the background metric, the scalar field enters the radial action directly through the scalar-dependent mass of the probe $m(\varphi)$. We first evaluate the radial integral on the exact massless scalar-tensor background and derive an explicit expression for the scattering angle at arbitrary PM order. Then we extend the calculation to ESGB gravity and derive a general expression for the scattering angle in the expansion of both $1/j$ and $\epsilon$. We show that the scattering angle at $n$PM is a polynomial of degree at most $n-1$ in the Gauss-Bonnet coupling $\alpha$, and derive a general expression for the coefficient of each power of $\alpha$.

\subsection{ Scattering in the scalar-tensor background}\label{subsec:st-angle}
We consider a probe with mass $m(\varphi)$ moving in the scalar-tensor background given in \eqref{metricST}. The mass $m(\varphi)$ is regarded as an arbitrary analytic function of the scalar field which  we expand around $\varphi_0$.

\subsubsection{Hamilton-Jacobi approach}
From the worldline action in \eqref{action_st}, the four-momentum reads $p_{\mu}= m(\varphi) g_{\mu\nu}u^{\nu}$, which satisfies the on-shell condition
\begin{equation}
\begin{aligned}
\label{onshell}
g^{\mu\nu}p_{\mu}p_{\nu} & =  -m^2(\varphi)
\end{aligned}
\end{equation}
Denoting the energy and angular momentum of the probe by $E$ and $J$, respectively, we have 
\begin{equation}
\begin{aligned}
p_{t} & =  -E, ~~~ p_{\psi} = J.
\end{aligned}
\end{equation}
Here $m(\varphi)$ denotes the scalar-dependent mass of the probe particle. Its asymptotic value is denoted by 
\begin{equation}
\begin{aligned}
m &  = m(\varphi_0) \end{aligned}
\end{equation}
so that $E=m\gamma$. Restricting the motion to the equatorial plane, i.e. $\theta =\frac{\pi}{2}$ and $p_{\theta} = 0$, we can separate the variables in the action as 

\begin{equation}
\begin{aligned}
\label{action}
S & =  -E t + 	J \psi  + S_{R}(R),~~~p_{R} = \frac{dS_{R}}{d R} 
\end{aligned}
\end{equation}
Substituting \eref{action} into \eref{onshell}, we use the Hamilton-Jacobi relation \cite{Damour:2016scattering,Damour:2017highenergy}
$p_{\mu}=\d_{\mu}S$ and obtain
\begin{equation}
\begin{aligned}
\label{chipuov2}
-\frac{E^2}{A(R)} + A(R) p_{R}^2 + \frac{J^2}{C(R)} & =  - m^2(\varphi),~~ p_{R} = \pm\frac{1}{A(R)} \sqrt{E^2-A(R)\Big[m^2(\varphi) + \frac{J^2}{C(R)}\Big]  }
\end{aligned}
\end{equation}
Then the scattering angle $\chi$ can be obtained by differentiating the radial action at fixed $E$,
\begin{equation}
\begin{aligned}
\label{eq:radialangle}
\frac{\pi+\chi}{2} & =   \frac{\d }{\d J} \int _{R_{min}}^{\infty}  dR~ p_{R} =  \int _{R_{min}}^{\infty}  \frac{JdR}{C(R)\sqrt{E^2 -A(R)\Big[ m^2(\varphi) +\frac{J^2}{C(R)}\Big] }}   .
\end{aligned}
\end{equation}
Introducing the dimensionless variables,
\begin{equation}
\begin{aligned}
\label{dimensionless}
r & =  \frac{R}{GM}, ~~j = \frac{J}{GMm}, ~~ y = \frac{j}{r},~~
\eta = \sqrt{\gamma^2-1},\\   
q & = \sqrt{s^2+1},~~ \gamma  = \frac{E}{m},~~x = \frac{GM}{R}=\frac{y}{j},~~
\mu(x) = \frac{m(\varphi(x))}{m}
\end{aligned}
\end{equation}
and substituting the metric functions and the scalar field given in \eqref{solmetricst} and \eqref{AC} into \eqref{eq:radialangle}, we obtain
\footnote{
The upper integration limit is actually determined by $y_*=\frac{jGM}{R_{\min}}$, which approaches $\eta$ in the limit $j\to\infty$. Expanding the integrand in $1/j$ generates singularities at $y=\eta$. Following \cite{Damour:2017highenergy}, we evaluate the resulting integrals order by order using the Hadamard finite part (FP).}
\begin{equation}
\begin{aligned}
\label{0etaint}
\frac{\pi +\chi}{2} & =  \int _{0}^{\eta} \frac{dy}{\sqrt{\gamma^2 (1-2q\frac{y}{j})^{2-\frac{2}{q}} -(  1-2q\frac{y}{j}  )^{2-\frac{1}{q}}\mu^2(x) - (1-2q\frac{y}{j}) y^2            }} \\
& \equiv  \int _0^{\eta} \frac{dy}{\sqrt{\Delta_0(y)  +\displaystyle\sum_{n\geq 1}\Delta_n(y) (\frac{y}{j})^n   }}
\end{aligned}
\end{equation}
where the coefficients under the square root are 
\begin{equation}
\begin{aligned}
\Delta_0(y)&=\eta^2-y^2,\qquad
\Delta_n(y)=\overline\Delta_n+2qy^2\delta_{n,1},\qquad n\geq1,\\
\overline\Delta_n
&=\gamma^2(-2q)^n\binom{2-\frac{2}{q}}{n}
-\sum_{k=0}^{n}(-2q)^{n-k}\binom{2-\frac{1}{q}}{n-k}
\frac{1}{k!}\left.\frac{\rmd^k\mu^2(x)}{\rmd x^k}\right|_{x=0} 
\end{aligned}
\end{equation}
where we have introduced the generalized binomial coefficient
$\binom{z}{n}  = \frac{1}{n!} \prod_{k=0}^{n-1} (z-k)
$.

\subsubsection{Scattering angle at arbitrary PM order}

Expanding the square root in \eref{0etaint} gives 
\begin{equation}
\begin{aligned}
\frac{1}{\sqrt{\Delta_0+\sum_{n\geq 1} \Delta_n (\frac{y}{j})^n}} & =  \sum_{n \geq 0} \a_n(y) \Big(\frac{y}{j}\Big)^n
\end{aligned}
\end{equation}
where the coefficients $\a_n$ can be written as
\begin{equation}
\begin{aligned}
\label{eq:bell-coefficient}
\a_n & =  \frac{1}{n!}\sum_{k=0}^n \frac{(-1)^k (2k-1)!!}{2^k}\Delta_0^{-k-\frac{1}{2}} B_{n,k}(1!\Delta_1,2!\Delta_2,\cdots, n! \Delta_n)
\end{aligned}
\end{equation}
where $B_{n,k}$ denotes the partial Bell polynomial. The scattering angle can therefore be expanded as
\begin{equation}
\begin{aligned}
\label{intechiover2}
\chi & = \sum_{n\geq 1} \frac{\chi_n}{j^n},~~~\frac{\chi_n}{2} = \int _0^\eta dy~ y^{n} \alpha_n(y).
\end{aligned}
\end{equation}
The recurrence relation for the beta function gives
\begin{equation}
\begin{aligned}
\label{betafun}
I_{p,k}\equiv \int_0^\eta
\frac{y^p\,\rmd y}{(\eta^2-y^2)^{k+1/2}}
=\frac{\eta^{p-2k}}{2}\,
\mathrm B\!\left(\frac{p+1}{2},\frac12\right)
\prod_{i=0}^{k-1}\frac{2i-p}{2i+1},
\end{aligned}
\end{equation}
where the product equals one for $k=0$.

To expose the $y$ dependence of each coefficient, we introduce the partition set
\begin{equation}
\begin{aligned}
\label{eq:partition-constraints}
\mathcal P_n & =  \left\{\mathbf j=(j_1,\ldots,j_n)\in\mathbb N_0^n:
\sum_{m=1}^n m j_m=n\right\}, \\
|\mathbf j| & =  \sum_{m=1}^n j_m.
\end{aligned}
\end{equation}
For each $\mathbf j\in\mathcal P_n$, the Bell-polynomial index is $k=|\mathbf j|$. Rewriting~\eqref{eq:bell-coefficient} in terms of these
partitions gives
\begin{equation}
\begin{aligned}
\alpha_n(y)={}&
\label{an}
		\sum_{\mathbf j\in\mathcal P_n}
		\frac{(-1)^{|\mathbf j|}(2|\mathbf j|-1)!!}{2^{|\mathbf j|}}
			\frac{\displaystyle\prod_{m=2}^n\overline\Delta_m^{\,j_m}}
		{\displaystyle\prod_{m=1}^n j_m!}
			\frac{\Delta_1(y)^{j_1}}
		{(\eta^2-y^2)^{|\mathbf j|+1/2}} .
\end{aligned}
\end{equation}
Only $\Delta_1(y)=\overline\Delta_1+2qy^2$ carries additional $y$ dependence, and
\begin{equation}
\begin{aligned}
\label{D1}
\Delta_1(y)^{j_1}=\sum_{\ell=0}^{j_1}\binom{j_1}{\ell}
	\overline\Delta_1^{\,j_1-\ell}(2q)^\ell y^{2\ell}.
\end{aligned}
\end{equation}
Substituting \eqref{an} and \eqref{D1} into \eqref{intechiover2} reduces every term to the beta-type
integral~\eqref{betafun}. 
For $p=n+2\ell$ and $k=|\mathbf j|$, combining $I_{p,k}$ with the prefactor in~\eqref{eq:bell-coefficient} gives
\begin{equation}
\begin{aligned}
\label{eq:gamma-simplification}
\frac{(-1)^k(2k-1)!!}{2^k}\,I_{p,k}
=\frac{\eta^{p-2k}}{2}\,
\mathrm B\!\left(\frac{p+1}{2},\frac12\right)
\prod_{i=0}^{k-1}\left(\frac p2-i\right)
=\frac{\eta^{p-2k}}{2}\,\mathcal W_{p,k},
\end{aligned}
\end{equation}
where for integers $N\ge1$ and $r\ge0$ we define
\begin{equation}
\begin{aligned}
\label{eq:scattering-weight}
\mathcal W_{N,r}\equiv r!\binom{N/2}{r}\,\mathrm B\!\left(\frac{N+1}{2},\frac12\right)
=\begin{cases}
\displaystyle \frac{\pi (N-1)!!}{N!!}\,r!\binom{N/2}{r}, & N\ \text{even},\\[10pt]
\displaystyle \frac{2 (N-1)!!}{N!!}\,r!\binom{N/2}{r}, & N\ \text{odd}.
\end{cases}
\end{aligned}
\end{equation}
Collecting the coefficient of $j^{-n}$ we obtain the following expression for the $n$PM coefficient of the scattering angle
\begin{equation}
\begin{aligned}
\label{eq:all-order-chi}
\frac{\chi_n}{2}=\frac12
\sum_{\mathbf j\in\mathcal P_n}
\frac{\prod_{m=2}^n\overline{\Delta}_m^{\,j_m}}{\prod_{m=1}^n j_m!}
\sum_{\ell=0}^{j_1}\binom{j_1}{\ell}
\overline{\Delta}_1^{\,j_1-\ell}(2q)^\ell
\eta^{\,n+2\ell-2|\mathbf j|}
\mathcal W_{n+2\ell,\,|\mathbf j|}.
\end{aligned}
\end{equation}
For even $n$, terms with $|\mathbf j|-\ell>n/2$ vanish, further restricting the sum in \eqref{eq:all-order-chi}. Evaluating \eqref{eq:all-order-chi} through 5PM, we obtain
\begin{equation}
\begin{aligned}
\frac{\chi_1}{2}
&= \frac{\overline{\Delta}_1}{2\eta}+2q\eta ,
\qquad
\frac{\chi_2}{2}
= \frac{\pi}{8}
\bigl(2\Delta_2+6q\overline{\Delta}_1+15q^2\eta^2\bigr),
\\[3pt]
\frac{\chi_3}{2}
&= -\frac{\overline{\Delta}_1^3}{24\eta^3}
+\frac{\overline{\Delta}_1}{2\eta}
\bigl(\Delta_2+2q\overline{\Delta}_1\bigr)
+\eta\bigl(\Delta_3+4q\Delta_2+12q^2\overline{\Delta}_1\bigr)
+\frac{64}{3}q^3\eta^3 ,
\\[3pt]
\frac{\chi_4}{2}
&= \frac{3\pi}{128}
\Bigl[8\Delta_2^2+16\overline{\Delta}_1\Delta_3
+80q\overline{\Delta}_1\Delta_2
+140q^2\overline{\Delta}_1^2
\\
&\qquad{}+8\eta^2
\bigl(2\Delta_4+10q\Delta_3
+35q^2\Delta_2+105q^3\overline{\Delta}_1\bigr)
+1155q^4\eta^4\Bigr],
\\[3pt]
\frac{\chi_5}{2}
&= \frac{\overline{\Delta}_1^5}{160\eta^5}
-\frac{\overline{\Delta}_1^3}{24\eta^3}
\bigl(2\Delta_2+3q\overline{\Delta}_1\bigr)
+\frac{\overline{\Delta}_1}{2\eta}
\Bigl[\Delta_2^2+\overline{\Delta}_1
\bigl(\Delta_3+6q\Delta_2+8q^2\overline{\Delta}_1\bigr)\Bigr]
\\
&\quad{}+2\eta
\Bigl[\overline{\Delta}_1\Delta_4+\Delta_2\Delta_3
+3q\bigl(\Delta_2^2+2\overline{\Delta}_1\Delta_3\bigr)
+24q^2\overline{\Delta}_1\Delta_2
+40q^3\overline{\Delta}_1^2\Bigr]
\\
&\quad{}+\frac{4\eta^3}{3}
\bigl(\Delta_5+6q\Delta_4+24q^2\Delta_3
+80q^3\Delta_2+240q^4\overline{\Delta}_1\bigr)
+\frac{1792}{5}q^5\eta^5 .
\end{aligned}
\end{equation}
In the limit of vanishing sensitivity, $s=0$, the above results reproduce the  scattering angle in the Schwarzschild background through 5PM \cite{Dlapa:2023hsl}. For a probe of constant mass, our general expression also reproduces the scattering angle in the Janis-Newman-Winicour spacetime through seventh order in the inverse impact parameter~\cite{Duan:2020deflection}.

\subsection{Scattering in the ESGB background}\label{subsec:esgb-angle}
We now extend the derivation to ESGB theory based on the metric and the scalar field obtained in section 2. The scalar-tensor result derived in the previous subsection provides the zeroth-order contribution in the expansion in $\epsilon$.

\subsubsection{Scattering angle at arbitrary PM order}\label{subsec:scatteringkernel}
The on-shell condition for the probe now reads 
\begin{equation}
\begin{aligned}
\label{eq:ESGB-onshell}
g^{\mu\nu}p_\mu p_\nu & =-m^2(\varphi(R;\epsilon)) 
\end{aligned}
\end{equation}
Using the same dimensionless variables introduced in \eqref{dimensionless}, and substituting the metric $A(R;\epsilon)$, $C(R;\epsilon)$ and $\varphi(R;\epsilon)$ into \eqref{eq:radialangle}, we have the formula
\begin{equation}
\begin{aligned}
\label{eq:ESGB-y-integral}
\frac{\pi+\chi}{2}
&=\int_0^{\eta }
\frac{\rmd y}{\sqrt{\overline\Delta(x;\epsilon)-(AC/R^2)y^2}},
\qquad x=y/j ,
\end{aligned}
\end{equation}
where 
\begin{equation}
\begin{aligned}
\label{eq:ESGB-delta-bar}
\overline \Delta(x;\epsilon) & = \left(\frac{C}{R^2}\right)^2 \left[\gamma^2  - A \mu^2(x;\epsilon)\right],~~\mu(x;\epsilon) \equiv \frac{m(\varphi(R;\epsilon))}{m}
\end{aligned}
\end{equation}
In the scalar-tensor background, $\frac{AC}{R^2} = 1 -2qx$, so that only $\Delta_1(y)$ depends explicitly on $y$ among $\Delta_n(y)$ with $n\geq 1$. 
In ESGB gravity, the Gauss-Bonnet coupling introduces higher-order corrections to $\frac{AC}{R^2}$, giving rise to additional $y^2$-dependent terms in the expansion.

We expand the scattering angle in $\frac{1}{j}$ and $\epsilon$,
\begin{equation}
\begin{aligned}
\additionalequationlabel{eq:STplusGB}
\label{eq:doubleseries}
\chi=\sum_{n\ge1}\frac{\chi_n(\epsilon)}{j^n},\qquad
\chi_n(\epsilon)=\chi_n^{\mathrm{ST}}+\sum_{k\ge1}\frac{\epsilon^k}{k!}\chi_{n,k}.
\end{aligned}
\end{equation}
To compute $\chi_{n,k}$, we expand the radicand in \eqref{eq:ESGB-y-integral} in powers of $x$ and $\epsilon$,
\begin{equation}
\begin{aligned}
\label{eq:ESGB-radicand}
\overline\Delta-\frac{AC}{R^2}y^2
&=\Delta_0(y)+\sum_{h\ge1,\,a\ge0}\Delta_{h,a}(y)\,x^h\epsilon^a,
\end{aligned}
\end{equation}
where $\Delta_{h,a}(y)\equiv y^2u_{h,a}+\eta^2v_{h,a}$, with the coefficients $u_{h,a}$ and $v_{h,a}$ given by
\begin{equation}
\begin{aligned}
\label{eq:doublebackground}
u_{h,a}
&=-\left.\frac{1}{h!\,a!}
\partial_x^h\partial_\epsilon^a
\left(\frac{AC}{R^2}\right)
\right|_{x=\epsilon=0},\\[6pt]
v_{h,a}
&=\left.\frac{1}{h!\,a!}
\partial_x^h\partial_\epsilon^a
\left(\frac{\overline\Delta}{\eta^2}\right)
\right|_{x=\epsilon=0}.
\end{aligned}
\end{equation}
Here we generalize the partition set introduced in \eqref{eq:partition-constraints} as
\begin{equation}
\begin{aligned}
\label{eq:ESGB-partitions}
\mathcal P_{n,k}
&=\left\{(\mathbf p,\mathbf t)\,\bigg|\,
p_{h,a},t_{h,a}\in\mathbb N_0,\quad
{\sum_{h,a}h(p_{h,a}+t_{h,a})=n,\quad
\sum_{h,a}a(p_{h,a}+t_{h,a})=k}
\right\}.
\end{aligned}
\end{equation}
For $k\ge1$, evaluating the integral~\eqref{eq:ESGB-y-integral} using Eqs.~\eqref{eq:gamma-simplification} and~\eqref{eq:scattering-weight} gives
\begin{equation}
\begin{aligned}
\label{eq:allnkGamma}
\chi_{n,k}=k!\,\eta^n
\,{\sum_{(\mathbf p,\mathbf t)\in\mathcal P_{n,k}}}\,
\mathcal W_{n+2|\mathbf p|,\,|\mathbf p|+|\mathbf t|}
\prod_{h,a}
\frac{u_{h,a}^{\,p_{h,a}}v_{h,a}^{\,t_{h,a}}}{p_{h,a}!\,t_{h,a}!},
\end{aligned}
\end{equation}
where $|\mathbf p|=\sum_{h,a}p_{h,a}$ and $|\mathbf t| = \sum_{h,a} t_{h,a}$.

The $n$PM terms in \eqref{eq:doubleseries} are proportional to $\frac{\epsilon^k}{j^{n+2k}}=(\frac{\alpha m^2}{J^2})^k j^{-n}$, where $j=\frac{J}{GMm}$ as in \eqref{dimensionless}. The coefficients $u_{h,a}$ and $v_{h,a}$ vanish for $h<3a+1$. Together with \eqref{eq:ESGB-partitions}, this implies the constraint $k\le n-1$.
We thus obtain
\begin{equation}
\begin{aligned}
\label{eq:strictPM}
\left.\chi\right|_{n\mathrm{PM}}
=\frac{1}{j^n}\left[
\chi_n^{\mathrm{ST}}
+\sum_{k=1}^{n-1}\frac{\chi_{n+2k,k}}{k!}
\left(\frac{\alpha m^2}{J^2}\right)^k
\right],\qquad n\ge1.
\end{aligned}
\end{equation}
At fixed asymptotic masses, scalar charge and probe response coefficients, the $n$PM scattering angle is a polynomial of degree at most $n-1$ in the coupling $\alpha$. For $k=n-1$, only the leading terms of order $x^{3k+1}$ contribute. Since $\varphi-\varphi_0 = \mathcal{O}(x)$ we have $f'(\varphi) = f_1 + \mathcal{O}(x)$. Consequently, the coefficient of $\alpha^{n-1}$ depends on the coupling function only through $f_1^{n-1}$.
\section{Conclusions}\label{sec:conclusion}
In this paper, we studied the conservative dynamics of compact binaries in the probe limit of massless scalar-tensor (ST) theories and extended our analysis to Einstein-scalar-Gauss-Bonnet (ESGB) gravity. Starting from the exact static, spherically symmetric solution of massless ST theories, we obtained an explicit expression for the scattering angle at each PM order, which retains the full velocity dependence and allows for a general analytic dependence of the probe mass on the scalar field. We then extended the calculation to ESGB gravity. At fixed asymptotic mass and scalar charge, we derived recursion relations for the metric functions and the scalar field at arbitrary order in the GB coupling $\alpha$. Using the resulting background, we obtained an explicit expression for the scattering angle at arbitrary post-Minkowskian order.

Our results provide a systematic description of the conservative dynamics of compact binaries in the probe limit and serve as a benchmark for higher-order studies of compact binary dynamics in scalar-tensor theories and ESGB gravity. 
The expression we obtained will contribute to the study of theories beyond general relativity, in particular, the construction of effective-one-body models in these theories, which could be used to develop theory-dependent gravitational-wave templates and further facilitate the searches for signatures of new physics in future gravitational-wave observations.

\acknowledgments
I thank Zhengwen Liu, Gabriel Luz Almeida and Yuchen Du for their helpful discussions and insightful guidance.
This work was supported in part
by the Start-up Research Fund of Southeast University
(No. RF1028624160). Large language models were used for language polishing and consistency checks of selected results, while the author takes full responsibility for the results.

\appendix
\addtocontents{toc}{\protect\setcounter{tocdepth}{1}}
\clearpage

\section{Further results in ESGB gravity}\label{app:checks}

\subsection{Consistency checks with known results}
The GB corrections enter at 2PM through $\chi_{4,1}$ and at 3PM through $\chi_{5,1}$ and $\chi_{7,2}$.
Following the notation of Juli\'e and Berti~\cite{JulieBerti2019}, we label the central body by $A$ and the probe by $B$, with $m_A^0=M$ and $m_B^0=m$ and $\alpha_I(\varphi)\equiv \rmd\ln m_I(\varphi)/\rmd\varphi$ and $\beta_I(\varphi)\equiv \rmd\alpha_I(\varphi)/\rmd\varphi$ for $I=A,B$. Denoting $\alpha_A^0=s$, $\alpha_B^0=m'(\varphi_0)/m$ and $m''(\varphi_0)/m=\beta_B^0+(\alpha_B^0)^2$, equation \eqref{eq:allnkGamma} then gives the following coefficients
\begin{equation}
\label{eq:GBangles}
\begin{aligned}
\chi_{4,1}&=\frac{3\pi}{2}f_1\eta^2\big[\alpha_A^0(3\gamma^2-1)+\alpha_B^0\big],\\
\chi_{5,1}&=\frac{16\eta}{15}\Big\{f_1\Big[
\alpha_A^0(30+134\eta^2+116\eta^4)-2\eta^2(1+2\eta^2)(\alpha_A^0)^3\\
&\quad+\alpha_B^0\big(15+28\eta^2+(30+54\eta^2)(\alpha_A^0)^2\big)
+5\alpha_A^0\big[(3-2\eta^2)(\alpha_B^0)^2-\eta^2\beta_B^0\big]\Big]\\
&\quad-f_2\eta^2\alpha_A^0\big[(8+12\eta^2)\alpha_A^0+3\alpha_B^0\big]\Big\},\\
\chi_{7,2}&=\frac{1024}{35}f_1^2\eta^5\big[(4(\alpha_A^0)^2+3)\eta^2+3(\alpha_A^0)^2+2+3\alpha_A^0\alpha_B^0\big].
\end{aligned}
\end{equation}

\paragraph*{Post-Newtonian limit.}
With $b=J/(m_B^0\eta)$ and $v=\eta/\gamma$, the leading low-velocity GB term at 2PM is
\begin{equation}
\label{eq:GBPNcheck}
\begin{aligned}
\Delta\chi_{\rm GB}^{\rm PN}
&=\frac{3\pi\alpha(Gm_A^0)^2 f_1(2\alpha_A^0+\alpha_B^0)}{2b^4v^2}, 
\end{aligned}
\end{equation}
which agrees with the result obtained from the two-body Lagrangian of Juli\'e and Berti~\cite{JulieBerti2019} in the probe limit.
To check our 3PM result, we further compute the contribution to the scattering angle arising from the iteration of the GB interaction in \cite{JulieBerti2019} with the Newtonian potential, obtaining $$\chi_{5,1}=16f_1(2\alpha_A^0+\alpha_B^0)(1+\alpha_A^0\alpha_B^0)\eta+\mathcal O(\eta^3),$$ in agreement with \eqref{eq:GBangles}.

\paragraph*{Static black hole solution.}
As a second check, we impose horizon regularity on body $A$. This fixes $\alpha_A^0=-\epsilon f_1/2+\mathcal O(\epsilon^2)$~\cite{JulieBerti2019,Julie2023Scalarization,AlmeidaZhou2024} and cancels the logarithmic terms, leaving
\begin{equation}
\label{eq:BHfirstmatching}
\begin{aligned}
\varphi_{\rm BH}-\varphi_0
=\epsilon f_1\left(\frac{x}{2}+\frac{x^2}{2}+\frac{2x^3}{3}\right)+\mathcal O(\epsilon^2).
\end{aligned}
\end{equation}
To compare with the static black hole solution in~\cite{AlmeidaZhou2024}, we denote their radial coordinate by
$\rho$ and relate their metric functions to ours by
\begin{equation}
\begin{aligned}
A(R) &= n(\rho)\sigma^2(\rho), \qquad
C(R) = \rho^2, \qquad
\frac{dR}{d\rho} = \sigma(\rho),
\end{aligned}
\end{equation}
where $R-\rho\to(q-1)GM$ as $\rho\to\infty$. Their dimensionless
coupling parameter and scalar charge are identified with
$\epsilon_{\rm AZ}=f_1\epsilon/4$ and $D=-GMs$, respectively.
With these identifications, we find that our metric and scalar field
agree with their seventh-order solution through $x^{22}$.
Computing the scattering angle from their solution, we recover \eqref{eq:GBangles} on the black-hole branch. For $f_1\ne0$, we also verify the coefficients of the highest powers of $\alpha$ in \eqref{eq:strictPM} through quadratic order in $\alpha_A^0$ at 6PM, linear order at 7PM and zeroth order at 8PM.

\paragraph*{Higher derivatives of the Gauss-Bonnet coupling.}
We extract the ESGB correction to the scattering angle,
$\Delta\chi_{\rm GB}\equiv\chi^{\rm ESGB}-\chi^{\rm ST}$. On the black-hole branch, the leading contribution to $\Delta\chi_{\rm GB}$ proportional to $f_1^{k-1}f_k$ reads
\begin{equation}
\label{eq:AZgenericangle}
\begin{aligned}
\frac{\epsilon^k f_1^{k-1}f_k}{j^{k+3}}\,\alpha_B^0\eta^{k+1}c_k,\qquad
c_k=\frac{12\sqrt{\pi}\,\Gamma((k+4)/2)}
 {2^{k-1}(k-1)!(k+2)\,\Gamma((k+5)/2)} .
\end{aligned}
\end{equation}
Using the fields obtained in~\cite{AlmeidaZhou2024}, we recover the same coefficients through $k=7$, including $c_5=5\pi/4096$, $c_6=1/3150$ and $c_7=7\pi/983040$.
\par
%

{\let\c\bibcedilla\normalem
\bibliographystyle{unsrt}
\bibliography{references}
}

\end{document}